# Connecting Climate Projections to Disaster Impacts and Economic Vulnerability through an Interactive Visual Analytics Dashboard

Peter Waldert, David Kneidinger, Patrick Hanfstingl, Judith Heinzl, Jakob Zenz, Valentin Lasse Weis, Iris de Vries, and Tobias Schreck

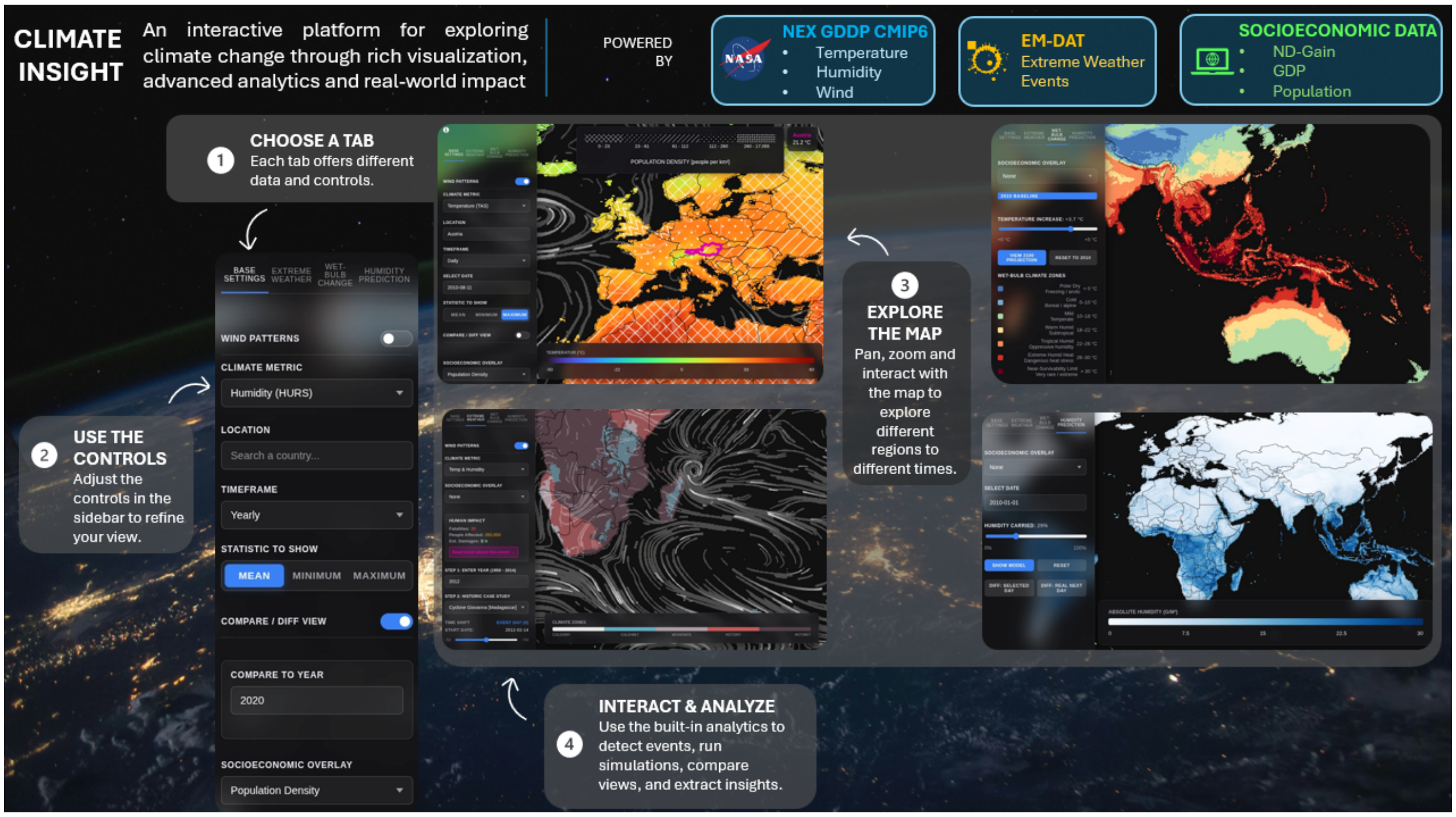

**Figure 1:** *Graphical abstract of the climate insight system. The system links three data sources - NEX-GDDP-CMIP6 climate projections, EM-DAT disaster records, and socioeconomic indicators - into a single exploratory workflow. The four main interaction steps are: (1) choose an analysis tab, (2) refine the view through the sidebar controls that select the climate variable, temporal resolution, location, and overlays, (3) pan and zoom the map to explore regions and time points, and (4) run the built-in analytics to detect events, compare views, and extract insights.*

**Abstract**— Climate projections describe how heat, humidity, and wind will evolve over the coming decades, yet their human consequences - disasters, economic damage, and vulnerability - typically remain hidden in separate datasets and tools. We present an interactive visual analytics dashboard, built on the NEX-GDDP-CMIP6 archive, that links projected atmospheric conditions to historical disaster records and socioeconomic context such as GDP per capita and population density. The dashboard combines these dimensions into a single exploratory workflow that lets non-experts and domain analysts alike trace the path from a changing atmosphere to its impact on people.

## 1 Introduction

Analysing multi-decadal climate archives like NASA Earth Exchange (NEX)-Global Daily Downscaled Projections (GDDP)-Coupled Model Intercomparison Project Phase 6 (CMIP6) involves high-dimensional complexities. Traditional tools isolate interdependent variables - temperature, humidity, and wind - into separate views, obscuring the compounding atmospheric dynamics that drive extreme weather. Moreover, existing portals show the state of the atmosphere but rarely its human consequences, as disasters, economic costs, and the vulnerability of affected populations remain disconnected from physical data.

Visual analytics can transform this synthesis into an intuitive experience, since blending overlapping metrics into a single interface allows users to instantly identify multi-variable hazards, trace thermodynamic mechanics, and connect continuous physical trends with discrete socioeconomic impacts. We frame the dashboard as a public-facing science communication tool that requires no meteorological expertise and offers analysts in economics and the social sciences an explorable entry point into climate data.

Our solution addresses three major challenges: client-side performance bottlenecks when streaming high-resolution raster tiles, simplifying multi-variable matrices into readable semantic climate zones, and enabling seamless coordinate wrapping during global map panning. As shown in Figure 1, the interactive workflow follows a four-step pipeline, in which each analysis tab is selected via the control panel on the left side of the interface.

*Peter Waldert, Patrick Hanfstingl, Judith Heinzl, Jakob Zenz, and Tobias Schreck are with the Institute of Visual Computing, Graz University of Technology, Graz, Austria. David Kneidinger, Valentin Lasse Weis, and Iris de Vries are with the Wegener Center for Climate and Global Change, University of Graz, Graz, Austria.*

Our system tackles these requirements: **R1** - Exploring Climate Change: Temperature, **R2** - Exploring Climate Change: Humidity, **R3** - Zooming, **R4** - Wind Patterns, **R5** - Extreme Weather Events, **R6** - Toy Climate Model, **R7** - Performance, **R8** - Economic Effects.

## 2 Background and Related Work

Interactive climate portals such as the Copernicus Interactive Climate Atlas [2] let users explore several climate datasets, such as CMIP-family projections and reanalyses, through maps displaying climate variables, but they typically present each physical variable in isolation and offer little support for overlaying them; our system is designed to address this limitation. Consumer weather applications such as Windy [16] show that animated atmospheric visualisation, including particle-based wind and pressure overlays, can reach a broad audience, but they focus on short-term weather forecasts and offer no connection to human impacts. Our system instead builds on the NEX-GDDP-CMIP6 daily downscaled projections spanning 1950 to 2100, and links this long-term physical record to historical disaster and socioeconomic data (see Section 3). For the combined temperature/humidity display, we adopt the bivariate colour-map methodology of Teuling et al. [11], who showed that two climate variables can be read from a single two-dimensional colour legend. We add a further country-level indicator by overlaying hatch patterns, an encoding orthogonal to this colour scheme. This follows Retchless and Brewer [9], whose user study of coincident-bivariate maps of temperature change and its uncertainty found that encoding the second variable as a pattern over the colour scheme keeps both variables more separable than encoding both in colour. Our animated wind layer adopts the animation approach of Jobard and Lefer [6], but replaces their evenly spaced streamlines with randomly seeded, trail-leaving particles. Polyoracle [7] similarly aims to make climate projections explorable in the browser through interactive visual analysis, using multi-criteria filtering and an agent for uncertainty assessment; our approach shares the goal of enabling interactive multi-variable exploration. Other work addresses the causes of climate change, e.g., in the high-impact construction industry [15].

## 3 Data

The platform integrates six data resources. Environmental baselines are derived from the NEX-GDDP-CMIP6 archive [12], tracking daily mean, minimum, and maximum temperature (`tas`, `tasmin`, `tasmax`) and relative humidity (`hurs`). We use the ACCESS-CM2 model throughout, with its historical run up to 2014 and the Shared Socioeconomic Pathway scenario SSP2-4.5 from 2015 to 2100. NEX-GDDP-CMIP6 provides wind speed only, so the wind vectors (`uas`, `vas`) come from the original ACCESS-CM2 CMIP6 output [4, 5], linearly interpolated onto the same $0.25°$ grid.

To map real-world impact, we cross-reference these baselines with historical disaster records from the Emergency Events Database (EM-DAT) [3], matched to anomalous grid cells by country and year. Finally, country-level context is provided by three socioeconomic metrics: Population Density [8], Gross Domestic Product (GDP) per capita [17], and the Notre Dame Global Adaptation Initiative (ND-GAIN) Climate Vulnerability Index [13].

## 4 System Design

The architecture implements a decoupled client-server workflow addressing all core requirements: tracking temperature (**R1**), humidity (**R2**), zooming workflows (**R3**), wind flows (**R4**), disaster hazards (**R5**), predictive modelling (**R6**), rendering optimisation (**R7**), and sociodemographic overlays (**R8**).

The Python backend parses Network Common Data Form, Version 4 (netCDF-4) and EM-DAT records and serves them to the frontend. The frontend asynchronously fetches these payloads and renders the continuous climate rasters beneath a synchronised D3-managed SVG vector layer that handles geopolitical boundaries and interactive historical disaster markers.

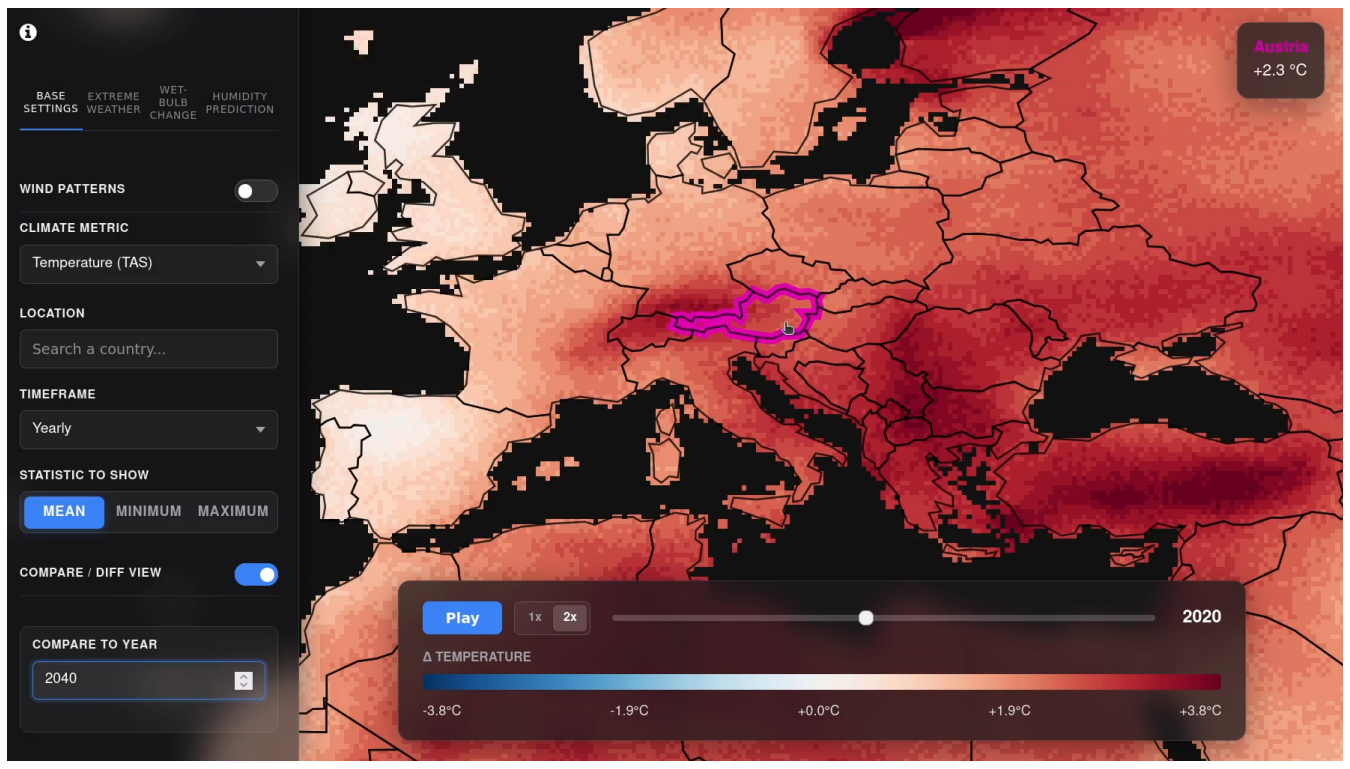

**Figure 2:** *Temperature difference view between two selected years. The left panel holds the aggregation options, the daily/yearly resolution toggle, and the difference selector; the baseline year is set via the number input and the comparison year via the bottom slider (with a play button for animation). The country name and exact value at the cursor are shown in the top-right corner.*

### R1 - Exploring Climate Change: Temperature

Temperature values are visualised as a heatmap based on rasterised temperature data. Country polygons are overlaid to provide additional geographical context.

Temperature values can be visualised at either daily or yearly temporal resolution. The dataset covers the period from 1950 to 2100, allowing selection of any day or year within this range. Daily values are selected via a date picker, while yearly values are chosen using a slider. For yearly data, three aggregation metrics are available: mean, minimum, and maximum temperature. A comparison mode enables visualisation of the difference between two selected years. In addition, an animation mode steps through consecutive years automatically. Hovering over a country highlights it and shows its name and the exact data value at the cursor in the upper-right corner. The full interface with all these features is shown in Figure 2.

### R2 - Exploring Climate Change: Humidity

Global relative humidity is rendered directly on an HTML5 Canvas. For multi-variable analysis, a bivariate colour matrix combines temperature and humidity. Each variable is discretised into three equal-width bins over a fixed physical range ($-50$ to 60 °C for temperature, 0 to $100\%$ for relative humidity), yielding a $3 \times 3$ colour matrix. All nine combinations are drawn on the map, while the legend summarises them as a horizontal bar of five reference zones - the four matrix corners plus its neutral centre (Cold & Dry, Cold & Humid, Moderate, Hot & Dry, Hot & Humid). This keeps the legend readable at a glance without reproducing every one of the nine cells. The classification operates on absolute values, so the displayed zones reflect the modelled atmospheric state at the selected date.

Sidebar controls allow users to isolate humidity fields, toggle statistical filters (Mean/Min/Max), or activate a “Compare / Diff View” that subtracts the grid values of a user-selected baseline year.

### R3 - Zooming

The interface pairs a continuous canvas map with a synchronised D3 SVG vector overlay. Geopolitical borders and the disaster-event markers - the circular nodes detailed in the extreme weather events task (**R5**) - dynamically alter their stroke scale and opacity depending on the zoom level to maintain crisp visibility.

Users can pan and zoom using standard mouse gestures, supported by horizontal coordinate wrapping. Additionally, typing a country name or choosing a historical event from the dropdown triggers an automated camera snap that centres and scales the viewport smoothly around the target bounding box.

## R4 - Wind Patterns

The wind visualisation enables the exploration of global wind patterns and their evolution over time. It is particularly relevant for the analysis of extreme weather events, as wind plays a major role in many of them.

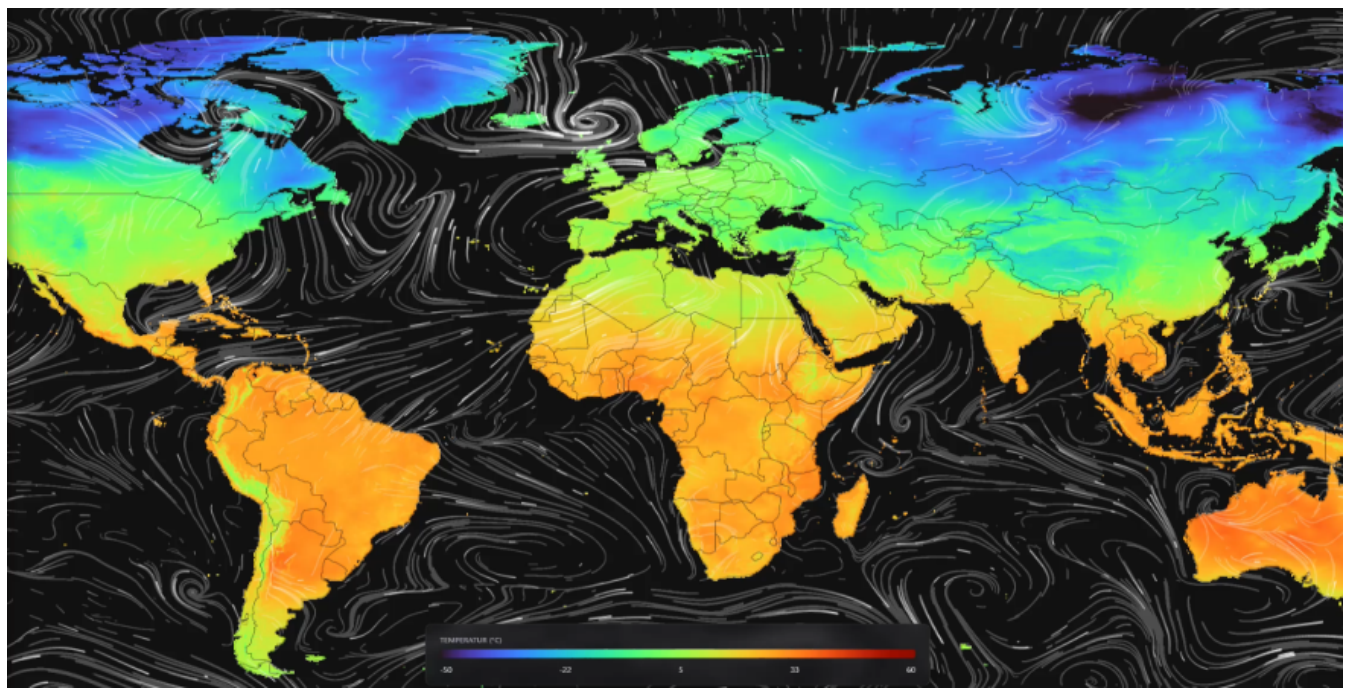

**Figure 3:** *Animated particle-based visualisation of global wind patterns. Particle speed and trail width encode the local wind strength.*

To visualise it, the ACCESS-CM2 wind vectors described in Section 3 are retrieved separately, as NEX-GDDP-CMIP6 contains no wind direction. The dataset consists of spatio-temporal data points providing northward and eastward near-surface (10 m) wind vectors for each location and time step. These wind vectors are used to construct a regular vector field that is placed on top of the other visualisation layers. A total of 1000 particles are randomly placed across the map and animated according to the vector field. In each frame, a particle moves by one explicit Euler step

$$x_{n+1} = x_n + ku\Delta x, \quad y_{n+1} = y_n + kv\Delta y, \tag{1}$$

where $u$ and $v$ are the eastward and northward wind components at the particle's grid cell, $\Delta x$ and $\Delta y$ the on-screen cell size, and $k = 0.04$ a constant speed factor. Particles respawn at a random position after at most 500 frames. The particles leave trails that fade over time to avoid visual clutter while preserving the perception of flow. The wind field is synchronised with the selected temporal resolution, shown either daily or aggregated yearly. Each frame animates a single static field, the daily mean or its yearly average; stepping or panning the timeline loads the corresponding field, across the same 1950 to 2100 range as the temperature view. Both particle velocity and trail width scale with local wind amplitude, so stronger winds give faster particles and thicker trails. Trails are clearly visible over oceans but harder to distinguish over land, where the colour field provides less contrast. Figure 3 shows the wind visualisation.

The wind visualisation overlay can be toggled on and off.

## R5 - Extreme Weather Events

This component links continuous atmospheric dynamics to discrete historical disasters and isolates high-impact events.

Historical disaster events from the EM-DAT database are mapped as translucent spatial nodes overlaid on the climate and wind vector fields. The radius of each marker encodes the number of people affected on a logarithmic scale, since these counts span several orders of magnitude. The scale is shared across all years, so marker sizes stay comparable when the user switches between years. This visually links atmospheric circulation with local socioeconomic impacts.

Users explore hazards via a dual-step filtering workflow. Inputting a target evaluation year (Step 1) generates global event markers and populates a case-study dropdown listing the individual filtered events (Step 2), as shown in Figure 4. Selecting an event triggers an automated camera and temporal snap to that localised coordinate bounding box and historical start date. A time-shift slider enables playback of wind and climate variables from 5 days prior to 5 days posterior ($\pm 5$d), with a panel listing fatalities, people affected, and estimated damages.

### Statistical Outlier Detection and Data Matching

To avoid map overcrowding, the backend computes a Z-score of the yearly maximum temperature (`tasmax`) for every grid cell, relative to a per-cell baseline climatology derived from the 1950 to 2014 historical period. Grid cells with $|Z| > 3$ are assigned to their country and joined with the EM-DAT records of the same country and year. Only disasters that coincide with such a temperature anomaly are shown, each placed at the centroid of the anomalous grid cells, so every marker pairs a recorded disaster with a temperature extreme of the modelled year. ACCESS-CM2 is a free-running climate model whose simulated days do not reproduce the observed weather of the same date. The match is therefore by country and year only, and the playback shows plausible conditions for the season and region; the observed circulation would require reanalysis data.

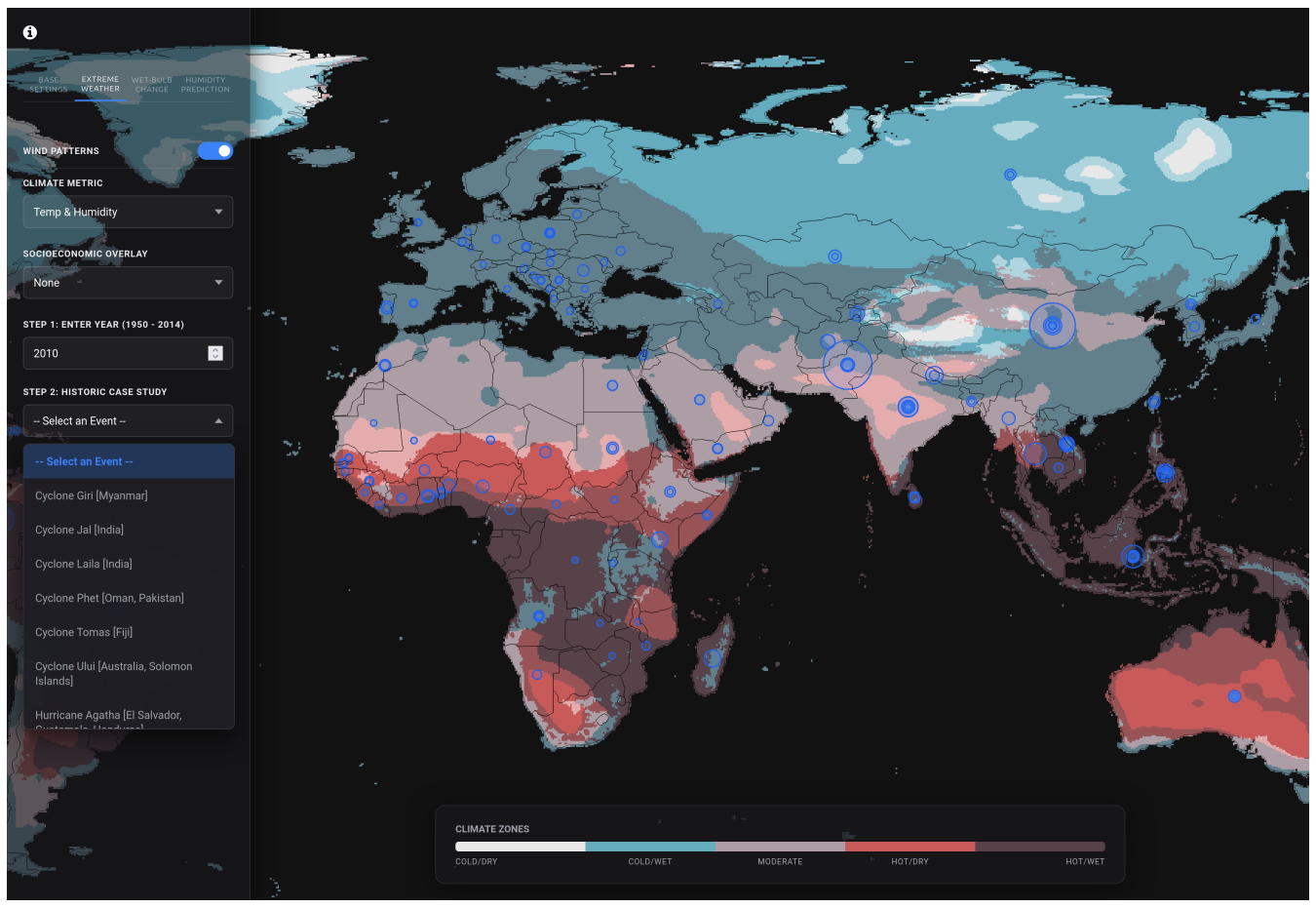

**Figure 4:** *Global overview of the extreme weather interface, mapping EM-DAT disaster events over the climate rasters. Marker radius encodes the number of people affected on a logarithmic scale. In the sidebar's dual-step workflow, entering a year (Step 1) populates the case-study dropdown (Step 2).*

## R6 - Toy Climate Model

Two lightweight physical toy models allow users to move beyond the projected data and explore hypothetical scenarios, similar to other live simulation interfaces [14].

The first toy model derives absolute humidity ($g/m^3$) from temperature and relative humidity, and models moisture transport by advecting each grid cell's relative humidity along the local wind vector (as no data is available over the ocean, ocean cells act as humidity sinks - a deliberate simplification, since oceans in reality act as moisture sources). It addresses the question of how much of tomorrow's humidity is just today's air blown somewhere else. The model is a proof of concept for exploring highly localised scenarios on the scale of kilometres and hours. Here, it runs on the scale of days, for simplicity and due to data availability. Over one day $\Delta t$, the air of a cell at latitude $\varphi$ and longitude $\lambda$ is displaced by

$$\Delta\varphi = \frac{v\Delta t}{R_E}, \quad \Delta\lambda = \frac{u\Delta t}{R_E \cos\varphi}, \tag{2}$$

where $u$ and $v$ are the eastward and northward wind speeds and $R_E$ the Earth's radius. The target is rounded to the nearest grid cell, and a user-chosen fraction $p$ of the relative humidity is moved there, simultaneously for all cells. The absolute humidity is computed according to

$$\mathrm{AH} = \frac{100 \cdot eM_w}{RT_k}, \quad e = 6.112 \cdot \exp\left(\frac{17.67 \cdot T}{T + 243.5}\right) \cdot \frac{\mathrm{RH}}{100}, \tag{3}$$

where the vapour pressure $e$ follows from Bolton's saturation vapour pressure approximation [1], $M_w$ denotes the molar mass of water, $R$ the universal gas constant, and $T_k$ the temperature in Kelvin. The result is shown as a sequential humidity heatmap, with an optional difference view comparing the transported result against the simulated absolute humidity of the selected day or the following day.

The second, smaller toy model classifies wet-bulb temperature into seven heat-stress zones (from Polar Dry to Near-Survivability Limit), shown as a categorical map. The wet-bulb temperature $T_w$ is computed from temperature $T$ and relative humidity RH using the Stull approximation [10], as

$$
\begin{aligned}
T_w &= T \arctan\left(c_1\sqrt{\mathrm{RH} + c_2}\right) \\
&+ \arctan(T + \mathrm{RH}) - \arctan(\mathrm{RH} - c_3) \\
&+ c_4(\mathrm{RH})^{1.5} \arctan(c_5\ \mathrm{RH}) - c_6,
\end{aligned}
\tag{4}
$$

with $c_1, ..., c_6$ empirical constants obtained by Stull [10].

For the moisture-transport model, users select a date and a transport percentage via a slider, apply the model, and can compare the result against the simulated next-day values or the selected baseline day. For the wet-bulb model, a slider adds a warming offset (0 to 5 °C) to the 2010 baseline temperature; alternatively, the actual 2100 projection can be displayed for comparison.

### R7 - Performance

Rendering performance is addressed at both ends of the pipeline. On the server, raw netCDF-4 rasters are spatially subsampled and ocean-masked before delivery, reducing payload sizes for client-side streaming. On the client, the continuous raster fields are drawn in an optimised HTML5 Canvas loop, while only the sparse vector geometry (borders and event markers) is handled by the SVG layer. To ensure fast rendering of yearly data, all daily data is prefetched and then locally aggregated into yearly values, effectively acting as a cache. If the required yearly data is not available locally, a subset of daily data points is sampled, fetched through concurrent requests, and then aggregated to compute the yearly values.

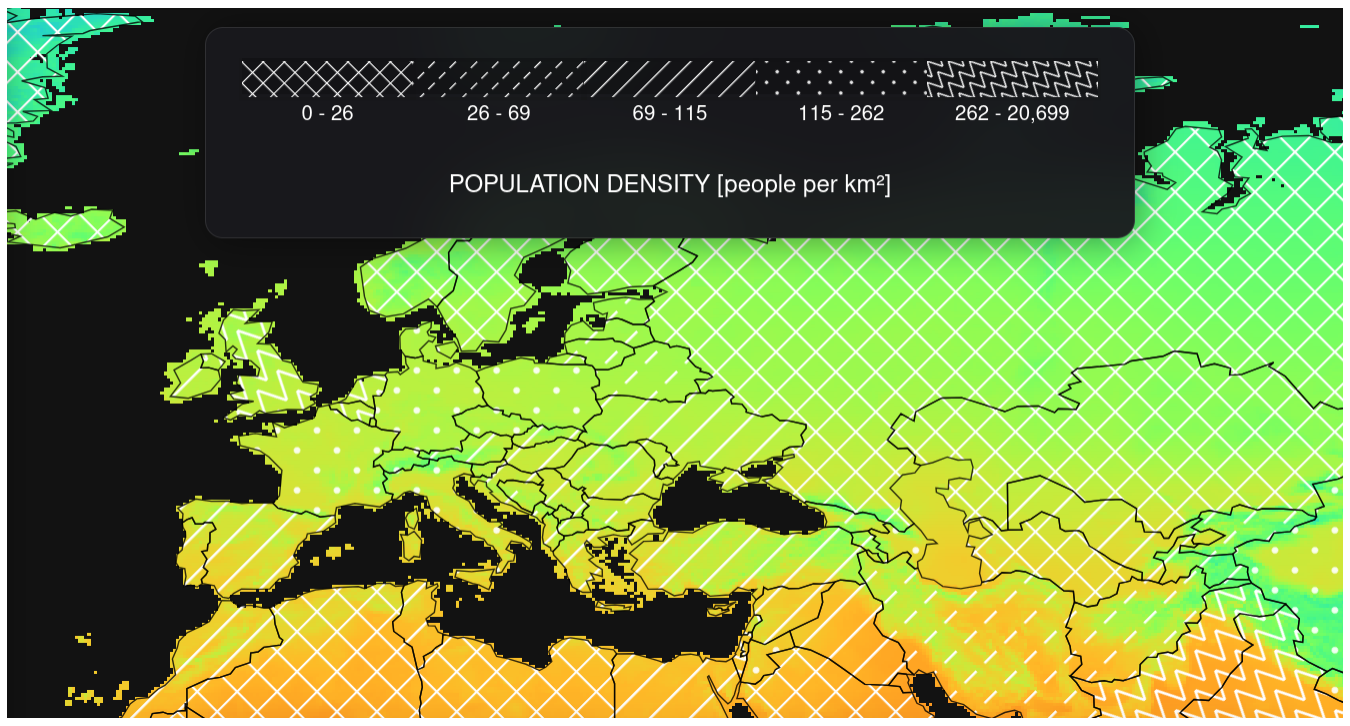

**Figure 5:** *Country-level socioeconomic overlay (here population density), encoded as hatch patterns on top of the climate visualisation.*

### R8 - Economic Effects

For this task, additional socioeconomic data link climate conditions to their impact on society and identify the most affected regions.

Multiple socioeconomic indicators are overlaid on the existing climate visualisations, encoded per country as a hatch pattern (Figure 5). This encoding was selected after comparing alternatives, as it adds a data layer without interfering with the established visualisations. Three indicators are included, all aggregated at the country level. Population density shows how many people may be affected by changing climate conditions. GDP per capita indicates adaptive capacity, as greater economic resources generally facilitate adaptation. The ND-GAIN index captures vulnerability and readiness to improve resilience in a single score. Where an indicator lacks full temporal coverage, partial time ranges are used. Five quantile-based bins, each holding the same number of countries, make each country’s relative position easy to read.

The socioeconomic overlay visualisation can be toggled on and off.

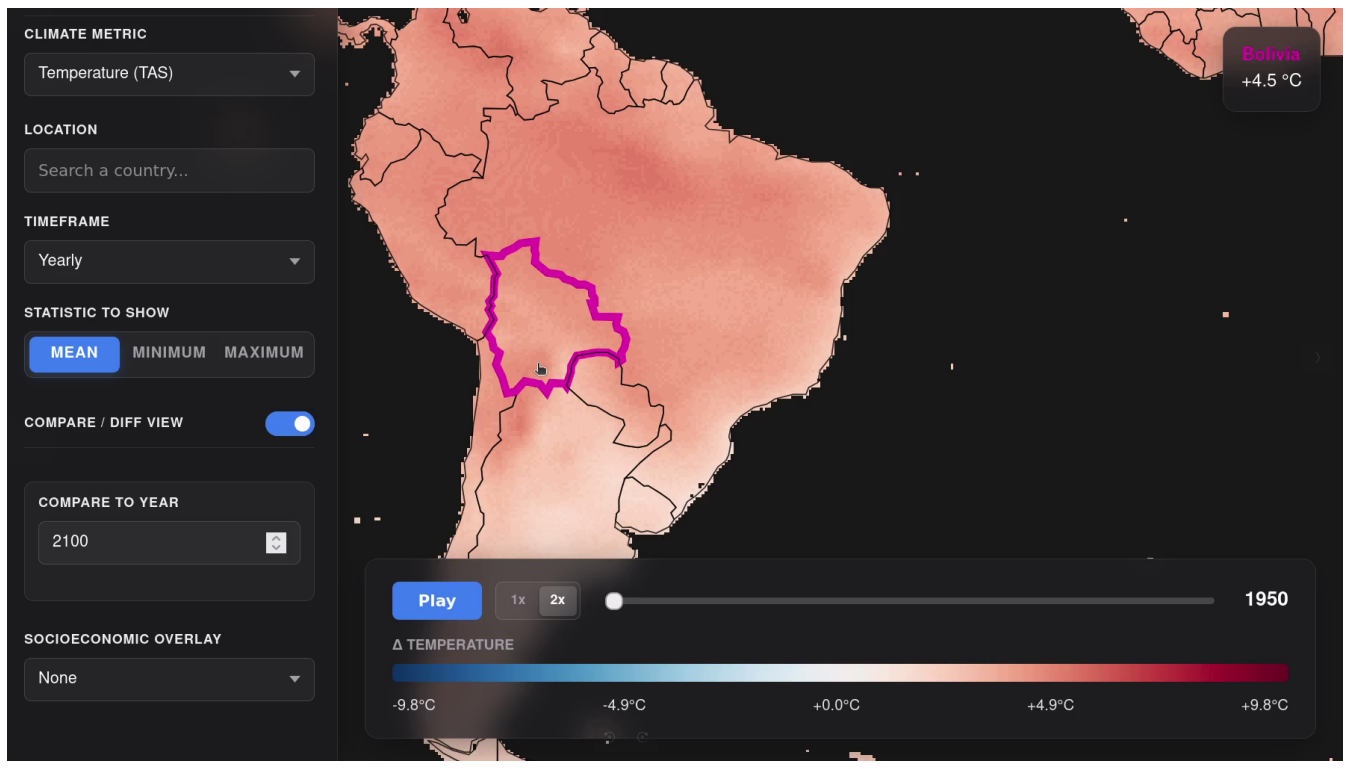

**Figure 6:** *Difference in mean temperature in Bolivia between 1950 and 2100, showing a strong long-term warming trend.*

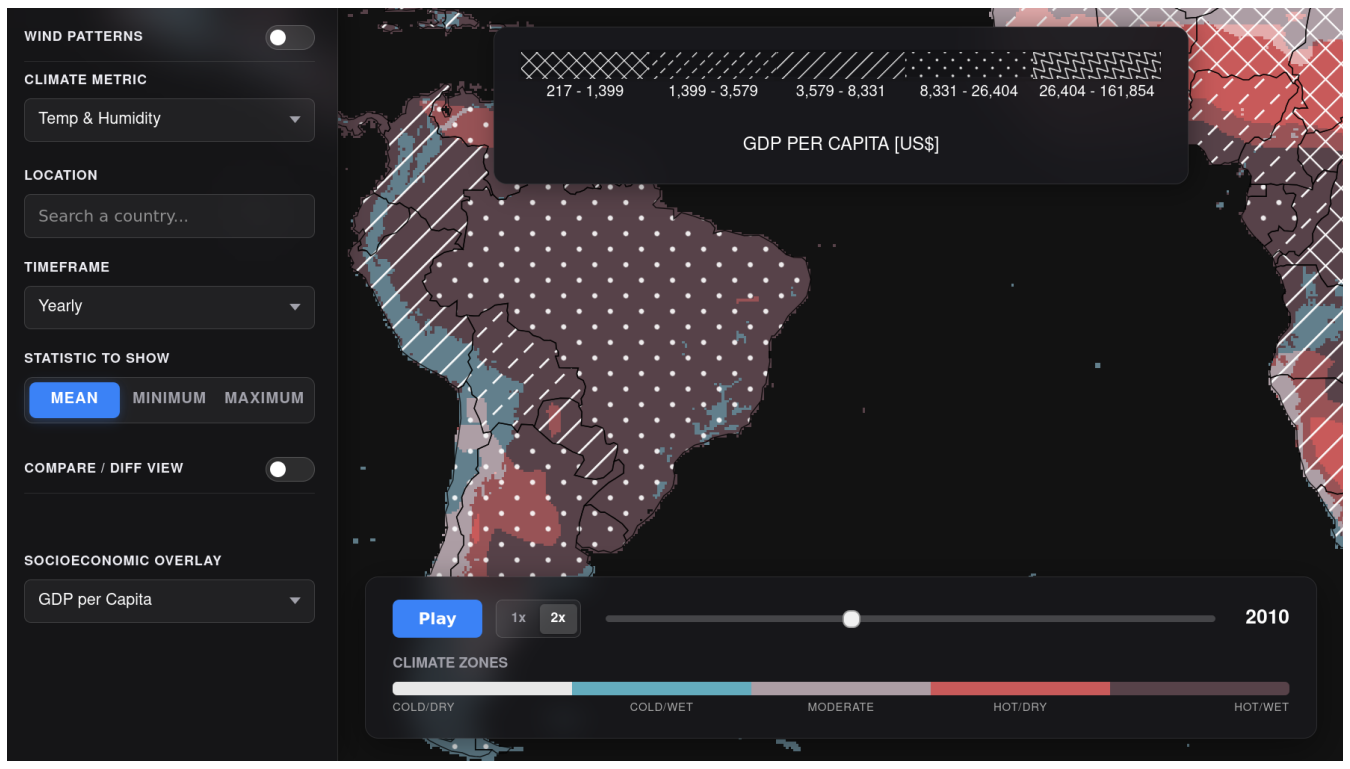

**Figure 7:** *GDP per capita across South American countries in 2024; Bolivia falls into a low-income bin, indicating lower climate resilience.*

## 5 Use Cases

Our system supports different ways of exploring climate data. A typical workflow starts with global temperature and humidity patterns. The combined visualisation makes it easy to spot regions with extreme conditions, such as hot-and-wet or cold-and-dry areas. The consecutive-year animation shows how these evolve over time, while the difference view highlights changes between two years. In Figure 6, the mean temperature in Bolivia rises by up to 4.5°C between 1950 and 2100 under SSP2-4.5, a strong warming trend. Since the view compares two individual years of a single model, interannual variability also contributes to this difference.

The next step links weather to human impact. Extreme weather events show how strongly climate can affect people, highlighting where large populations face severe hazards such as hurricanes or tornadoes. The socioeconomic overlays add context, as these regions are often densely populated with limited economic resources, increasing vulnerability. In Figure 7, Bolivia falls into the second-lowest GDP-per-capita bin among South American countries, indicating a lower capacity for climate resilience.

The final step explores how climate zones change under different future warming scenarios (wet-bulb change view), illustrating how warming affects regional habitability and the consequences of insufficient mitigation. In Figure 8, the worst case for Bolivia shifts most of the country towards dangerous heat stress, with some regions approaching near-survivability limits - conditions largely absent under low warming.

## 6 Future Work

Several extensions could deepen the analysis the dashboard supports. It is currently map-centred and does not yet include linked line charts; adding per-country or per-region time series would let users read long-term trends directly and filter at finer temporal granularity. The system also drops users into a global view with no guided entry point - the open “page zero” question of where to begin. Future work could add guidance, such as suggested starting questions or preconfigured selections, to help non-experts begin a concrete line of inquiry.

## 7 Conclusion

A central difficulty in visualising climate data is displaying many independent variables together while maintaining clarity. Naively stacking layers produces clutter, so part of the design effort went into keeping each encoding compatible with the others. The bivariate temperature/humidity colour map, the hatch-pattern socioeconomic overlay, and the wind field each represent a distinct dimension without obscuring the previous ones. The result lets users move from raw raster data to varied analytical applications. The extreme weather and wet-bulb views expose adverse effects of climate change, while the humidity prediction illustrates a more immediate physical process. By linking projected atmospheric conditions to disasters and economic vulnerability, the dashboard turns isolated readings into a single explanatory workflow - a public-facing science communication tool, as the Bolivia case study illustrates. Further steps might include, for example, linked time series views or a guided entry point, cf. Section 6.

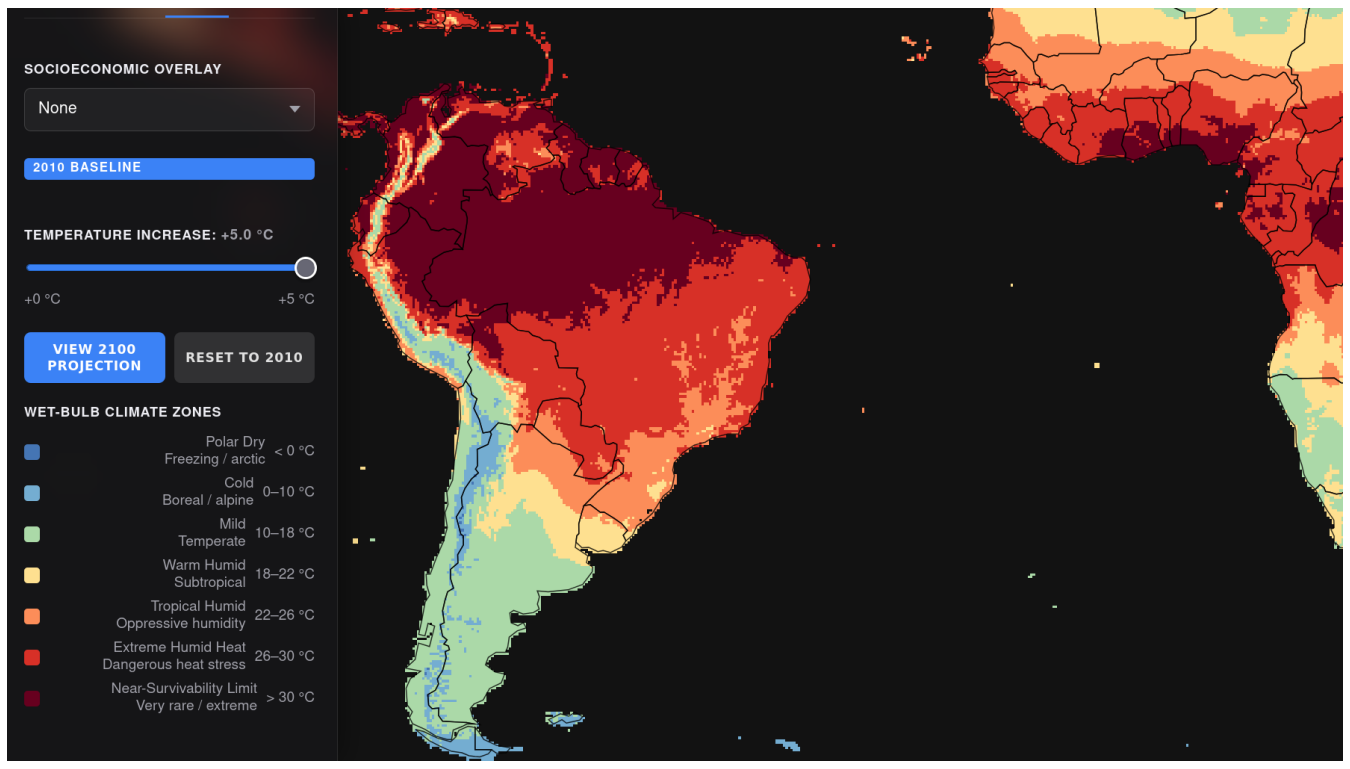

**Figure 8:** *Projected wet-bulb climate zones in Bolivia under high warming, with growing areas of dangerous and near-unsurvivable heat.*

## Acknowledgments

The authors used Claude to help with the code implementation and with language polishing of the manuscript.

## Glossary

***CMIP6* – Coupled Model Intercomparison Project Phase 6**
***EM-DAT* – Emergency Events Database**
***GDDP* – Global Daily Downscaled Projections**
***GDP* – Gross Domestic Product**
***ND-GAIN* – Notre Dame Global Adaptation Initiative**
***netCDF-4* – Network Common Data Form, Version 4**
***NEX* – NASA Earth Exchange**
***SSP* – Shared Socioeconomic Pathway**